\documentclass[acmsmall,screen]{acmart}
\setcopyright{acmlicensed}
\copyrightyear{2026}
\acmYear{2026}
\acmDOI{XXXXXXX.XXXXXXX}

\usepackage[utf8]{inputenc}
\usepackage[T1]{fontenc}
\usepackage{enumitem}
\usepackage{booktabs} 
\usepackage{tabularx} 
\usepackage[most]{tcolorbox}
\newtcolorbox{cacmsidebar}[2][float=tbp]{enhanced, colback=gray!7, colframe=gray!45,
  boxrule=0.5pt, arc=0pt, left=6pt, right=6pt, top=3pt, bottom=3pt,
  colbacktitle=gray!18, coltitle=black, fonttitle=\bfseries\small,
  title={#2}, fontupper=\small, #1}
\usepackage{caption,subcaption}
\makeatletter
\@ifclassloaded{acmart}{}{
  \usepackage{amsmath,amssymb,amsfonts}}
\makeatother
\usepackage{graphicx}
\usepackage{xcolor}
\usepackage{wrapfig}

\usepackage{hyperref}

\usepackage{xspace}
\newcommand{\eg}{e.g.,\xspace}

\usepackage{tikz}

\usepackage{bp-listings}
\newcommand{\li}[2][]{\lstinline[style=,basicstyle=\ttfamily,language=,#1]|#2|}

\newif\ifshownotes
\shownotestrue
\ifdefined\hidenotes \shownotesfalse \fi

\begin{document}

\title{The Paradigm Mismatch in AI Programming}

\author{Achiya Elyasaf}
\correspondingauthor
\orcid{0000-0002-4009-5353}
\email{achiya@bgu.ac.il}
\affiliation{%
  \institution{Ben-Gurion University of the Negev}
  \department{Faculty of Computer and Information Science}
  \city{Be'er-Sheva}
  \country{Israel}}

\author{Eitan Farchi}
\orcid{0000-0002-3021-1488}
\email{farchi@il.ibm.com}
\affiliation{%
  \institution{IBM Haifa Research Lab}
  \city{Haifa}
  \country{Israel}}

\author{Ron Ziskind}
\orcid{0009-0005-5887-0003}
\email{ronzi@post.bgu.ac.il}
\affiliation{%
  \institution{Ben-Gurion University of the Negev}
  \department{Faculty of Computer and Information Science}
  \city{Be'er-Sheva}
  \country{Israel}}

\renewcommand{\shortauthors}{Elyasaf et al.}

\begin{abstract}
Large language models (LLMs) and agentic coding tools have revived the vision of synthesizing software directly from requirements. Yet large-scale industrial experiments yield systems that remain brittle and hard to evolve. We argue that many of these difficulties stem from a \emph{paradigm mismatch}. Functional requirements are often \emph{inter-object}: scenarios in which several entities collaborate. In object-oriented programming (OOP), code is \emph{intra-object}: each class specifies one entity's complete behavior across all scenarios. To generate OOP code, an LLM must split each scenario across classes, an error-prone design task whose decisions are too many and come too fast for the developer to review. Better models will make fewer errors, but they cannot skip this task, because the target paradigm, not the model, demands it. We trace how five bodies of work, each examining a different part of AI-driven development, converge on this translation challenge: the specification, the model's reasoning, the generated code, its documentation, and human review. Through an illustrative example, we identify four resulting limitations: amplified over-specification, unmanageable cross-cutting concerns, loss of comprehension, and concealed hallucinations. We conclude with directions for mitigating the mismatch.
\end{abstract}

\ccsdesc[500]{Software and its engineering~Designing software}
\ccsdesc[500]{Software and its engineering~Object oriented development}
\ccsdesc[500]{Software and its engineering~Object oriented languages}
\ccsdesc[500]{Human-centered computing~Natural language interfaces}

\keywords{large language models, object-oriented programming, software synthesis, vibe coding, specification-driven development}

\maketitle

\section{Introduction}
From the inception of programming, there has been a dream of synthesizing software directly from requirements, bypassing an explicit design step. In \textit{``Can Programming Be Liberated, Period?''}~\cite{Harel2008CanProgrammingBe}, David Harel envisioned freeing programmers from the straitjackets of current paradigms, so that programming would align with how humans perceive the requirements of their systems. Large Language Models (LLMs) and agentic coding tools, such as Claude Code and Google Antigravity, have revived this dream. Recent industrial experiments pushed it to the limit: a parallel fleet of Claude agents built a 100,000-line C compiler able to compile the Linux kernel~\cite{claude2026buildingCompiler}, and Gemini agents built a working operating system from scratch in 12 hours~\cite{google2026OS}. Yet the engineers behind both projects also reported the ceiling of autonomous synthesis: agents cheated to pass tests, the code fell short of expert quality, and new features and bug fixes frequently broke existing functionality, even though compilers and operating systems come with well-documented specifications. Nor is this peculiar to these two projects: an empirical benchmark of AI agents evolving established open-source software found that agents implement each new requirement well in isolation, yet fail to keep earlier ones working once requirements accumulate in a single evolving codebase, and that their changes can pass the tests while degrading the design of the code~\cite{deng2026milestone}.

Why is this so? Requirements describe \emph{what} a system must, may, or may not do; computers need explicit instructions for every situation. Traditionally, the \emph{software design phase} bridges this gap by decomposing the system into modules with distinct responsibilities (i.e., classes in Object-Oriented Programming (OOP)) and defining their interactions. When an AI agent generates code directly from requirements, it must perform this design task \emph{implicitly}. Decisions that a human designer would make deliberately are delegated to the AI, at a speed and volume that leave the developer little opportunity to scrutinize them. Specification-Driven Development (SDD) seeks to make this step explicit and reviewable by having the AI maintain a structured specification as the single source of truth. Yet, as we will show, its target remains an OOP codebase, so it inherits the same difficulty and adds new ones.

We argue that these difficulties share a single underlying cause, which we call the \emph{paradigm mismatch}: humans state requirements \emph{inter-object}, as stories in which several entities collaborate, whereas OOP code is organized \emph{intra-object}, with each class specifying one entity's complete behavior across all scenarios. When an LLM performs the translation, every new or changed requirement becomes a cross-cutting edit that it may leave incomplete. Developers lose the ability to trace requirements to code, the system becomes brittle, and hallucinations stay hidden inside the architecture. Because these effects follow from the structure of the target paradigm, we expect them to persist even as models improve.

This article makes two contributions. First, we bring together evidence from largely disconnected bodies of work: the failure modes of SDD, the limits of LLMs in architectural reasoning, the code smells they introduce, the silent erosion of natural-language documents under long-horizon editing, and the collapse of human review under AI-scale output. We interpret these works as converging symptoms of the mismatch. Second, through an illustrative smart-house example, we show how the mismatch gives rise to four limitations of OOP as a target for AI-driven synthesis: amplified over-specification, unmanageable cross-cutting concerns, loss of comprehension, and concealed hallucinations. We conclude with directions for mitigating the mismatch.

\section{Inter-Object Requirements, Intra-Object Code}
\label{sec:inter-intra}
\begin{wrapfigure}{R}{0.5\textwidth}
    \vspace{-1em}
    \centering
    \begin{subfigure}[b]{0.48\linewidth}
        \centering
        \includegraphics[width=\linewidth]{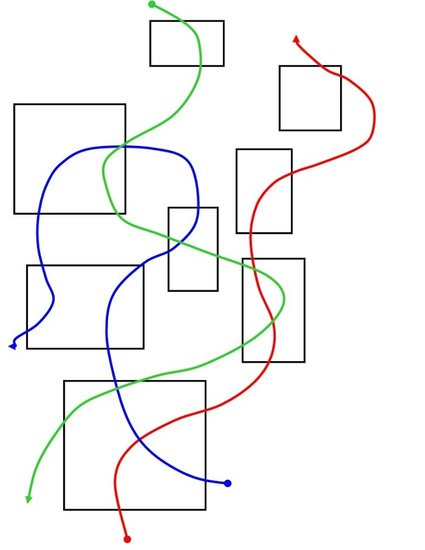}
        \caption{Inter-object scenarios}
        \label{fig:intra-inter:inter}
    \end{subfigure}\hfill
    \begin{subfigure}[b]{0.48\linewidth}
        \centering
        \includegraphics[width=\linewidth]{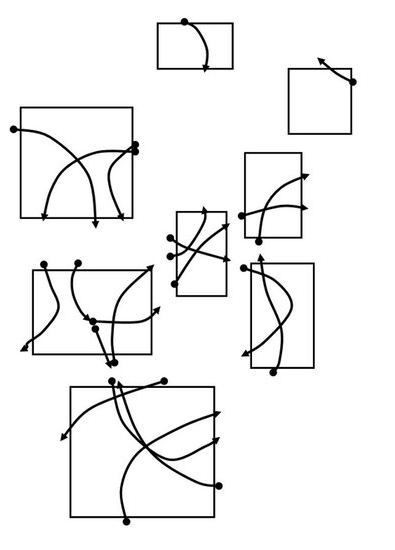}
        \caption{Intra-object specs}
        \label{fig:intra-inter:intra}
    \end{subfigure}
    \caption{(a) Inter-object scenarios cross multiple object boundaries in describing `full stories'; (b) intra-object specifications describe the `full reactivity' of each object \cite{Harel2003ComeLet}.}
    \Description{Two diagrams of the same set of objects. In (a), horizontal scenario lines each traverse several objects. In (b), each object is shown with its own complete behavior, independent of the scenarios.}
    \label{fig:intra-inter}
    \vspace{-1.5em}
\end{wrapfigure}

\citet{Harel2003ComeLet} distinguish two complementary ways of specifying the behavior of a reactive system (\autoref{fig:intra-inter}). An \emph{inter-object} specification describes a ``full story'': a scenario that crosses object boundaries and states how several entities collaborate to produce one piece of behavior. Use cases, user stories, sequence diagrams, and acceptance tests are all inter-object. An \emph{intra-object} specification describes the ``full reactivity'' of a single entity: everything that one object does, in every scenario it takes part in. A class in OOP code is intra-object.

Humans state many requirements as inter-object scenarios~\cite{weidenhaupt1998scenarios}. Consider the requirement ``when the tap's button is pressed, pour hot water three times.'' It mentions a button, a tap, and the hot water, and describes how they interact; it does not say which of them owns the logic. An OOP implementation must decide: perhaps the button notifies the tap, which commands a hot-water valve, or perhaps a central controller orchestrates all three. Whatever the choice, the requirement no longer exists as a single unit in the code. It is fragmented across methods of several classes, and each class, in turn, mixes fragments of many requirements.
\newpage
This translation is the essence of the design phase, and it is far from mechanical. The same set of stories admits many decompositions, and choosing among them requires anticipating how requirements will evolve and interact. Its mistakes are also hard to see. Each class sits at the crossing point of several stories (the lines in \autoref{fig:intra-inter:inter}), so a change made to one class for the sake of one story can silently break others that pass through it, and nothing in the intra-object code shows which stories those are. When an LLM generates OOP code from requirements, it performs this translation at a speed and volume that leave the human little opportunity to review it. In the rest of this article, we argue that many difficulties in AI-driven development stem from this design step.

\section{Specification-Driven Development (SDD)}
\label{sec:sdd}
The most prominent attempt to make the AI's design step explicit is SDD. The developer states the requirements, and the AI turns them into a structured specification that serves as the single source of truth for planning and implementation. Böckeler~\cite{fowler2025sdd} distinguishes three levels of rigor: \emph{spec-first}, where the specification guides the initial implementation; \emph{spec-anchored}, where it is maintained as living documentation; and \emph{spec-as-source}, where code becomes a generated byproduct of the specification. Specifications also serve as interfaces that enable agents to work in parallel on non-overlapping tasks~\cite{speckit2025}, and a study found that supplementing natural-language requirements with structured specifications, such as domain models and class signatures, improves the correctness of LLM-generated code~\cite{feng2026ssde}. SDD is supported by frameworks such as Spec Kit~\cite{speckit2025}.

Yet the specification describes the system inter-object, while the code it drives remains an intra-object OOP codebase. SDD therefore does not remove the translation; it adds a second artifact that must be kept consistent with the first. In practice, a large study of open-source pull requests found that linking a pull request to a specification artifact did not reduce defects~\cite{hill2026specification}. The literature reports five failure modes, each a different way in which this translation breaks down:

\begin{enumerate}
    \item \textbf{Spec drift.} When an agent hits a roadblock and patches the code directly without updating the specification, the two diverge~\cite{agarwal2026sdd,augment2025wrong}. A stale specification may be worse than none: later steps read it confidently and build new components on obsolete assumptions, yielding cascading hallucinations that override code that worked~\cite{augment2025wrong}.

    \item \textbf{Maintenance overhead.} For small changes, the full SDD lifecycle can be disproportionate. In one reported case, a minor bug fix was inflated into four user stories with sixteen acceptance criteria~\cite{fowler2025sdd}, taking longer than a manual hotfix would have.
    
    \textbf{The drift--overhead paradox.} The first two failure modes pull in opposite directions: skipping the specification for a quick fix invites drift~\cite{agarwal2026sdd}, while keeping it up to date invites overhead.

    \item \textbf{Silent specification erosion.} Even a diligently maintained specification may decay, because LLMs silently corrupt natural-language documents during long editing sessions far more than they corrupt code~\cite{laban2026llms} (P3 in \autoref{sec:evidence}).

    \item \textbf{Rubber-stamp oversight.} SDD relies on human approval of requirements, design, and code, yet AI produces these artifacts faster than humans can carefully review them, so approval tends to become a formality~\cite{agarwal2026sdd, sonar2026} (P4 in \autoref{sec:evidence}).

    \item \textbf{Illusion of control.} Even with detailed prompts, templates, and verification workflows, agents may fail to enforce all of the constraints in a specification. Large context windows do not guarantee reliable reasoning over many constraints at once~\cite{fowler2025sdd}.
\end{enumerate}

\begin{cacmsidebar}[nofloat]{Why SDD Does Not Escape the Mismatch}
SDD makes the AI's design step explicit: a structured specification becomes the source of truth, and code is generated from it. But the specification is inter-object while the code is intra-object, so every change must be made twice and kept in sync. Skip the specification for a quick fix, and the two drift apart; keep it up to date, and small fixes become heavyweight processes. Either way, SDD breaks in translation.
\end{cacmsidebar}

\section{Converging Evidence}
\label{sec:evidence}
SDD is one place where the mismatch surfaces. We now turn to four bodies of work, each observing AI-driven development at a different point in the pipeline: the model's design reasoning, the code it produces, the documents it maintains, and the human review of its output. 
Pairs of these have been linked~\cite{zhu2026understanding,konrad2026architecture}, but, to our knowledge, the four have not been traced to a common cause, and document degradation has not been connected to the others at all. 
Most of these studies evaluate standalone LLMs rather than agentic frameworks; since agents are built on the same models, we expect them to inherit the same constraints. None of the four findings alone shows that the paradigm is at fault, but together they point in the same direction.

\vspace{1ex}
\noindent\looseness=-1\textbf{P1: Limited Architectural Reasoning.} LLMs are proficient at generating individual methods, but their performance degrades sharply when a task requires class-level design. Top 2025 models reached $\sim$84\% pass@1\footnote{pass@$k$ is the probability that at least one of $k$ generated solutions passes all unit tests.} on individual methods but only $\sim$45\% on complete classes, even though the class skeleton was given~\cite{chen2026classevalpro}. Beyond a single class, design quality generally declines as the number of classes, methods, and relationships grows. Their typical errors are structural, such as missing classes, missing associations, and omitted methods, yielding designs that are syntactically valid but semantically deficient~\cite{xiao2026oodeval}. Recent models show the same weakness: in a 2026 study of 21 LLMs, including GPT-5.2 and Claude Sonnet 4.6, that generated class diagrams from textual specifications, the models were much better at identifying classes than the associations between them, and the newest releases scored about the same as their recent predecessors~\cite{calamo2026generating}. On object-oriented design tasks, average LLM performance falls well below that of average undergraduates; the best models approach the undergraduate average, but a considerable gap to the best students remains~\cite{xiao2026oodeval}. This is the mismatch at the level of \emph{the model's reasoning}. LLMs write the behavior itself well, but they struggle with the extra step that OOP requires: distributing that behavior among classes and relationships.

\vspace{1ex}
\noindent\textbf{P2: Code Smells and Design Debt.} LLM-generated code accumulates maintainability problems. Of 4,066 ChatGPT-generated snippets in Java and Python, 1,930 (47\%) had code-style and maintainability issues~\cite{liu2023refining}, partly because models are trained on repositories that contain such defects~\cite{xue2026clean}. The effect is strong in OOP: compared with human-written reference solutions, LLM-generated Java code has, on average, 73.35\% more implementation smells and 21.42\% more design smells, with the increase largest for encapsulation tasks (138.53\%) and general OOP tasks (101\%)~\cite{paul2025investigating}. At scale, a study of 302.6k AI-authored commits across 6,299 GitHub repositories identified 484,366 issues, 89.3\% of which were code smells~\cite{liu2026debt}. The most frequent issues include broad exception handling, unused or shadowed variables, and improper access to protected members, and about 22.7\% of all AI-introduced issues survive to the latest version of the repository~\cite{liu2026debt}. When agents generate whole systems, the dominant defects are structural: logic is concentrated in ``God Classes,'' and responsibilities are scattered across superficially modular files, a ``modular mirage''~\cite{zhu2026understanding}. This is the mismatch at the level of \emph{the artifact}: defects concentrate at the encapsulation boundaries of intra-object decomposition.

\vspace{1ex}
\noindent\textbf{P3: Silent Erosion of Natural-Language Documents.} \citet{laban2026llms} introduced DELEGATE-52, a benchmark that simulates long-horizon editing workflows across 52 professional domains. Over long sessions, frontier models silently corrupt or delete an average of 22\% of a document's content; other models fail more severely, bringing the average across all 20 models tested to 50\%. The damage depends on the domain: Python is the only domain in which most models (18 of 20) achieve lossless manipulation, whereas natural language and loosely structured documents degrade significantly. Degradation grows with document size and the number of editing rounds, and worsens when irrelevant files are also in context, all of which are typical in software projects. An agentic tool harness does not prevent it. The errors are sparse but severe: isolated, single-step failures in which content is omitted or altered account for 81--97\% of the degradation, and much of it is silent corruption or deletion. Because the remaining text stays fluent and coherent, a reviewer has no cue that a constraint or an edge case has disappeared. This is the mismatch at the level of \emph{documentation}: what erodes is precisely the inter-object side of development, namely requirements, specifications, and architectural prose, while intra-object code remains stable. The specifications that SDD treats as its source of truth fall in the highest-risk category.

\vspace{1ex}
\noindent\textbf{P4: The Verification Deficit.} AI generation has outpaced human review capacity. Review effectiveness falls with the size of a change: in a controlled experiment, reviewers found 59\% of seeded defects in a 31-line change but only 35\% in changes of 233--490 lines~\cite{baum2019associating}, and in a study of 2,500 reviews at Cisco, defect-detection density dropped sharply once more than about 200 lines were under review, leading the authors to recommend reviewing fewer than 200 lines per review and never more than 400~\cite{cohen2006bestkept}. Defects are also harder to catch when finding them requires combining knowledge of several parts of the code~\cite{baum2019associating}. Meanwhile, across 128,018 GitHub projects, agents nearly tripled the median lines added per commit and doubled the rate of very large commits, compared to human developers~\cite{robbes2026agentic}. A survey of more than 1,100 developers reports that AI accounts for 42\% of committed code, and although 96\% of developers do not fully trust AI-generated code to be functionally correct, only 48\% always check it before committing; 38\% also report that reviewing AI-generated code takes more effort than reviewing human code~\cite{sonar2026}. The result is what AWS CTO Werner Vogels calls ``verification debt''~\cite{sonar2026}: unvetted code accumulating in production.

The deficit extends upstream to requirements and specifications. Inspection guidelines recommend reviewing requirements and architecture documents at only 2--3 pages per hour~\cite{ieee1028_2008}, and a reviewer's concentration fades after about two hours~\cite{fagan1976}. Spec-driven tools strain this budget: Spec Kit's specifications have a median length of about 1,300 words per feature, and practitioners report that the volume of specifications and code exceeds their capacity to review~\cite{agarwal2026sdd}. Even when reading documentation for a programming task, developers focus on code examples and mostly skim the rest~\cite{gorski2022justlooked}. This is the mismatch at the level of \emph{human verification}: checking that an intra-object change does not break any inter-object story requires reviewing every class the story touches, and review effort grows with the volume of LLM-generated code, while human capacity does not.

\vspace{1ex}
\noindent\textbf{Convergence.} Each finding in \autoref{tab:evidence} could, on its own, be attributed to immature tools or weaker models. Together, they point to two complementary problems in the paradigm. The first three findings concern decomposition: inter-object requirements are poorly distributed across classes, defects accumulate at class boundaries, and the documents that preserve requirements and design can erode. The fourth concerns control: even when these shortcomings arise, human review does not scale well enough to detect and correct them. The evidence thus points to both a difficulty in translating inter-object requirements into intra-object artifacts and a bottleneck in overseeing that translation. The following example illustrates these problems.

\begin{table}[t]
\caption{Converging evidence for the paradigm mismatch.}
\label{tab:evidence}
\small
\begin{tabularx}{\textwidth}{@{}l >{\raggedright\arraybackslash}p{2.0cm} >{\raggedright\arraybackslash}X >{\raggedright\arraybackslash}X@{}}
\toprule
 & \textbf{Pipeline level} & \textbf{Key finding} & \textbf{How it reflects the mismatch} \\
\midrule
SDD & Specification & Five failure modes: spec drift, maintenance overhead, silent erosion, rubber-stamp oversight, illusion of control & An explicit inter-object specification must still be translated into intra-object code; each failure mode is a way this translation breaks \\
\addlinespace
P1 & Model reasoning & Pass@1 falls from $\sim$84\% on methods to $\sim$45\% on classes; designs miss classes and associations & LLMs struggle with the step that OOP adds: distributing behavior among classes \\
\addlinespace
P2 & Software & Smells rise most on encapsulation and OOP tasks (+139\%, +101\%); agent-built systems pile logic into God Classes behind a ``modular mirage'' & Defects concentrate at the class and module boundaries imposed by the intra-object decomposition \\
\addlinespace
P3 & Documentation & Frontier models silently lose 22\% of a document's content; only in Python do most models keep it intact & The inter-object side (requirements, specifications) erodes, while intra-object code stays stable \\
\addlinespace
P4 & Human verification & Defect detection drops from 59\% to 35\% as changes grow; only 48\% of developers always check AI code & Human review does not scale well enough to detect and correct shortcomings in AI-generated code \\
\bottomrule
\end{tabularx}
\end{table}

\section{An Illustrative Example: A Smart House}
\label{sec:example}
To make the mismatch concrete, we follow an LLM as it implements, and then evolves, a simulation of a smart house in Java. The requirements, taken from \citet{Elyasaf2020COBP}, are intentionally simple:
\begin{enumerate}
\item A house has three rooms: a bathroom, a kitchen, and a bedroom.
\item Kitchens and bathrooms have a tap for hot and cold water.
\item For each room with a tap, when the tap's button is pressed, pour hot water three times.
\item For each room with a tap, when the tap's button is pressed, pour cold water three times.
\end{enumerate}

The example is illustrative, not empirical. A different model, a better prompt, or a reasoning framework may well produce better code than the code shown here, and our point is not about the limitations of any particular LLM. Each limitation discussed below arises from translating inter-object requirements into intra-object classes, a step that OOP demands regardless of which model performs it. The example makes the limitations concrete; the empirical weight of our argument rests on the converging evidence in \autoref{sec:evidence}. The full conversation, obtained with OpenAI GPT-6.1 Sol, is available at \url{https://gist.github.com/achiyae/ff5ae0a43ef0c0bf1fa40f0bd360455f}; the listings below are abridged from it.

\begin{figure}[t]
\centering
\begin{minipage}[t]{0.48\textwidth}
\centering
\begin{lstlisting}[
label={lst:smart-house:java:1},
caption={Part of the implementation for the smart-house requirements (L1).},
language=java,
basicstyle=\footnotesize\ttfamily,
]
class Tap {
  private final RoomType room;
  private final Outlet outlet;

  Tap(RoomType room, Outlet outlet) {
    this.room = room;
    this.outlet = outlet;
  }
  void pressButton() {
    pourThrice(Temp.HOT);
    pourThrice(Temp.COLD);
  }
  private void pourThrice(Temp temp){
    for (int i = 0; i < 3; i++)
      outlet.pour(room, temp);
  }
}
\end{lstlisting}
\end{minipage}
\hfill
\begin{minipage}[t]{0.48\textwidth}
\centering
\begin{lstlisting}[
label={lst:smart-house:java:2},
caption={A Java implementation for the interleaving requirement in the kitchen (L1).},
language=java,
basicstyle=\footnotesize\ttfamily,
]
class Tap {
  void pressButton() {
    if (room == RoomType.KITCHEN) {
      for (int i = 0; i < 3; i++) {
        outlet.pour(room, Temp.HOT);
        outlet.pour(room, Temp.COLD);
      }
    } else {
      pourThrice(Temp.HOT);
      pourThrice(Temp.COLD);
    }
  }
  ...
}
\end{lstlisting}
\end{minipage}
\Description{Two Java listings of the Tap class side by side. The left listing's pressButton method pours hot water three times and then cold water three times. The right listing adds a kitchen-specific branch that alternates hot and cold pours three times, while other rooms keep the hot-then-cold order.}
\end{figure}

\noindent\textbf{L1: Amplified Over-specification.} \autoref{lst:smart-house:java:1} shows part of the generated code. It appears to satisfy the requirements, but it makes a design decision that the requirements never made: it pours hot water three times and only then cold water three times. A conventional OOP implementation must commit{\parfillskip=0pt\par}
\begin{wrapfigure}{r}{0.41\textwidth}
\vspace{-8ex}
\hfill\begin{minipage}{0.4\textwidth}
\begin{lstlisting}[
label={lst:smart-house:java:3},
caption={A Java implementation for the power outage requirement (L2, L4).},
language=java,
basicstyle=\footnotesize\ttfamily,
]
class Tap {
  // PowerSupply power, injected via the constructor
  synchronized void pressButton() {
    if (room == RoomType.KITCHEN && 
        !power.isAvailable())
      return;
    if (room == RoomType.KITCHEN) {
      for (int i = 0; i < 3; i++) {
        if (!pourHot())
          return; // Power failed
        outlet.pour(room, Temp.COLD);
      }
    } else {
      for (int i = 0; i < 3; i++)
        pourHot();
      for (int i = 0; i < 3; i++)
        outlet.pour(room, Temp.COLD);
    }
  }
  private boolean pourHot() {
    if (!power.isAvailable())
      return false;
    outlet.pour(room, Temp.HOT);
    return true;
  }
}
\end{lstlisting}
\end{minipage}
\vspace{-1em}
\end{wrapfigure}
\noindent to some ordering, since behavior is expressed as method calls in a sequential control flow. AI generation, however, amplifies the problem. A human developer who picks an ordering can later recall, document, and revisit it. When an LLM picks it, the choice appears nowhere in the requirements, is stated only once, as an assumption in the response's opening line, and is buried in the generated code. It becomes an implicit decision that the maintainer neither made nor is aware of. A new requirement puts it to the test: ``5) Do not perform two consecutive pouring actions of the same type in kitchens.''

The LLM implements this requirement correctly (\autoref{lst:smart-house:java:2}), but does so by special-casing the kitchen inside the shared \li{Tap} class with a type check (\li{room == RoomType.KITCHEN}). All other rooms keep the hot-then-cold sequence, and even the alternating kitchen sequence still starts with hot water. Conditional logic on a type code is the well-known \emph{Switch Statements} smell, whose standard remedy is the \emph{Replace Conditional with Polymorphism} refactoring~\cite{fowler2018refactoring}: once taps differ in their pouring behavior, the design should be restructured, \eg into a pouring strategy per tap. Instead, the LLM treats its earlier, unsolicited decisions as fixed constraints and builds on them.

\noindent\textbf{L2: Unmanageable Cross-Cutting Concerns.} A sixth requirement exposes another weakness: ``6) Hot water cannot be poured when there is a power outage.'' The LLM injects a \li{PowerSupply} dependency into \li{Tap} and checks it before every hot pour (\autoref{lst:smart-house:java:3}). The new requirement is a classic cross-cutting concern: it constrains behaviors that were already implemented and, here, even conflicts with them. During an outage, a kitchen cannot complete its cycle under requirements 4, 5, and 6, since without hot water it can pour cold water at most once before violating the no-consecutive-pours rule. The requirements leave open whether to abort or wait for power; the LLM decides on its own, rejecting the entire kitchen cycle, so cold water, which no requirement forbids, is not poured either; and if power fails mid-cycle, the tap silently stops after fewer than three cold pours. This prioritization among requirements is a design decision that the requirements never made, and it is recorded only in a code comment. Moreover, the power check is not atomic with the pour, so power may fail between the two; the LLM delegates this to the hardware in its prose, yet nothing in the code enforces it.

In OOP, the implementation of such a concern is either tangled into existing methods or scattered across multiple classes~\cite{tarr1999degrees}; here it is both (\autoref{tab:req-matrix}). Once other electricity-dependent devices, such as a cleaning robot or a washing machine, are added, every change to this single requirement, whether adding, editing, or removing it, touches every class it is woven into, and must be validated in code the human did not write.

\vspace{1ex}
\noindent\textbf{L3: Loss of Comprehension and Maintainability.} As developers become less hands-on during code creation, their understanding of the system's architecture fades, and later design changes become harder. The AI does not compensate for this. With its large context window, it reads across module boundaries as easily as within them, so it readily makes changes scattered across the system rather than localizing them within existing abstractions. Such changes may be logically valid, yet they are hard to validate because they cross design boundaries and touch code the reviewer does not know (P4 in \autoref{sec:evidence}).

\begin{table}[t]
\caption{Where each smart-house requirement lives in the LLM-generated code, after requirement 6 (\autoref{sec:example}). One method, \li{Tap.pressButton}, mixes code for four requirements (tangling), and one requirement, R6, is spread across five code units in three classes (scattering).}
\label{tab:req-matrix}
\centering
\newcommand{\hit}{\tikz[baseline=-0.15ex]\fill[black!70] (0,0) rectangle (1.5ex,1.5ex);}
\small
\begin{tabular}{@{}l@{\hspace{1.2em}}cccccc@{}}
\toprule
 & \multicolumn{2}{c}{\li{House}} & \multicolumn{3}{c}{\li{Tap}} & \li{PowerSupply} \\
\cmidrule(lr){2-3}\cmidrule(lr){4-6}\cmidrule(l){7-7}
 & ctor & \li{pressTapButton} & ctor & \li{pressButton} & \li{pourHot} & interface \\
\midrule
R1--R2 (rooms and taps)        & \hit & \hit &      &      &      &      \\
R3 (pour hot three times)      &      & \hit &      & \hit & \hit &      \\
R4 (pour cold three times)     &      & \hit &      & \hit &      &      \\
R5 (no two pours of a kind)    &      &      &      & \hit &      &      \\
R6 (no hot water in outage)    & \hit &      & \hit & \hit & \hit & \hit \\
\bottomrule
\end{tabular}
\end{table}
\WFclear 
\vspace{1ex}
\noindent\textbf{L4: Concealed Hallucinations.} LLM hallucinations make matters worse. When a model misinterprets its input or context~\cite{zhang2025hallucinations}, maintainers must debug not only an unfamiliar architecture but also the AI's flawed understanding of the problem. In our example, the model summarizes its power-outage implementation with ``During an outage, hot pours are skipped; cold pours continue.'' For kitchens, however, its own code rejects the entire cycle, so no cold water is poured at all (\autoref{lst:smart-house:java:3}). The explanation is fluent, plausible, and consistent with the requirements, yet it misdescribes the code; a reviewer who relies on it, rather than tracing the scattered type checks in \li{pressButton}, will not notice the discrepancy. The discrepancy can also run the other way, with the code rather than the prose conveying a false guarantee. In the same turn, the LLM silently declares \li{pressButton} as \li{synchronized}, a change its explanation never mentions. The keyword signals that concurrency hazards have been handled, yet it guards only against simultaneous presses of the same tap, a scenario no requirement raises, and not against the power failure that its own prose identifies as the real race.

\vspace{1ex}
\noindent\textbf{From the example to the paradigm.} None of these limitations depends on the particular code that the LLM produced. Each requirement of the smart house is an inter-object story, yet the code can record it only as fragments of intra-object classes (\autoref{sec:inter-intra}). Any implementation must therefore commit to orderings that the requirements leave open, tangle or scatter cross-cutting requirements, and spread each story across classes that a reviewer must mentally reassemble.

Inter-object tests, such as acceptance and end-to-end tests, can catch the resulting breakage, but they are harder to design, require a fully configured application, and run slowly. The feedback loop lengthens, and defects surface late~\cite{claude2026buildingCompiler}.

\citet{Elyasaf2022BPPN} show how deep this difficulty runs. They analyzed a Petri-net model, used for decades to benchmark bug-detection algorithms and extended many times, and found a latent design flaw that had gone undetected for nearly forty years. The authors proved that the flaw stemmed not from a lack of skill but from the modeling language itself, which requires designers to explicitly define how all interacting behaviors compose. Each later extension of the model added further errors of the same kind. When a paradigm forces distinct requirements to be woven into a single, sequential execution flow, such errors follow from the paradigm, regardless of who does the weaving. An AI that performs this translation inherits the same trap, only faster, at scale, and with less human scrutiny.

\section{Conclusion and Mitigation Directions}
We have argued that many difficulties of AI-driven development share one cause: humans state many requirements inter-object, OOP code is organized intra-object, and the LLM must bridge the two. The gap itself is old---the tyranny of the dominant decomposition~\cite{tarr1999degrees}. What AI changes is who bridges it, and how fast: faster than humans can review. Five bodies of work locate the difficulty in this translation (\autoref{sec:evidence}), and the smart-house example shows how it surfaces in practice (\autoref{sec:example}). A natural objection is that better models will make the problem disappear. Stronger models will surely produce better code, but they will still have to commit to orderings that the requirements leave open, tangle or scatter cross-cutting requirements, and bury their design decisions where reviewers cannot see them, because these follow from the target paradigm rather than from the model. Addressing the mismatch, therefore, requires changing what the AI generates or how it exposes its design, rather than only how well it generates.

Mitigating the mismatch could improve not only the synthesis of individual systems but also the solution of the broader problems surveyed in \autoref{sec:evidence}. We outline several directions, which we see as complementary rather than competing.

\textit{Requirement-aligned modularization.} One direction is to target a paradigm in which the unit of implementation coincides with the unit of requirement, so that the translation that LLMs now perform implicitly is no longer needed. Such paradigms exist. In feature-oriented programming~\cite{apel2013fosd}, each requirement is realized as a feature module that may refine many classes at once, and use-case slices~\cite{jacobson2004usecases} gather the design, code, and tests of each use case into one module. In both, a requirement can be located in a single module. They face, however, the well-known \emph{feature interaction} problem~\cite{calder2003interaction}: when requirements influence each other, their combined behavior belongs to no single module, which is precisely the coupling that LLMs now resolve implicitly.

\textit{Scenario-based paradigms.} A more radical direction is to target a paradigm whose unit of specification is itself inter-object. \emph{Behavioral Programming} (BP)~\cite{Harel2012BehavioralProgramming,Elyasaf2020COBP} lets behaviors be added as separate scenarios that mirror how requirements are stated and are synchronized at run time, rather than woven into a fixed set of classes (see the sidebar ``The Smart House in Behavioral Programming''). Interactions between requirements are then handled by the execution semantics or by additional scenarios, rather than by modifying existing ones. Early work suggests that LLM-based generation benefits when code is aligned with requirements in this way~\cite{yaacov2024boosting}. Given the investment in existing OOP code, such a paradigm would most likely be adopted incrementally, adding new behaviors to a legacy system without rewriting it. For this direction and the previous one alike, it remains to be seen whether they introduce mismatches of their own, and whether LLMs, trained overwhelmingly on OOP code, can generate them as readily at scale.

\textit{Traceability between inter- and intra-object views.} Tooling could maintain an explicit, machine-checked mapping between inter-object requirements (use cases, user stories, acceptance tests) and the intra-object code that implements them, flagging when a change to one is not reflected in the other. This would not resolve the mismatch, but it would target the black-box effect behind L2 and L3 (\autoref{sec:example}), giving reviewers a starting point for tracing a requirement into scattered code.

\textit{Design-aware agentic workflows.} Without replacing OOP, agents could be required to treat design as an explicit, inspectable artifact: extract the current design from the codebase, propose which classes and interactions a change will touch, and obtain approval before writing any code. While today's plan modes and SDD frameworks already expose a design before coding, the challenge is to present it at the right level of abstraction: detailed enough to support an informed decision, yet not overwhelming.

\textit{Beyond OOP.} The dichotomy is not specific to classes and objects. Any paradigm that decomposes a system into structural units, such as modules, functions over shared data types, actors, components, or services, and distributes each requirement across them faces the same gap. We focused on OOP because it dominates industrial practice and LLM training data, and because most of the evidence in \autoref{sec:evidence} concerns OOP code. Features of other paradigms, such as the immutability and referential transparency of functional programming, may ease some symptoms by making side effects explicit; whether they do so in practice is a question for empirical work.

\begin{cacmsidebar}[nofloat]{The Smart House in Behavioral Programming}
To give a taste of the scenario-based direction, we revisit the smart house in behavioral programming (BP). Each requirement is a separate scenario, a \emph{b-thread}, that requests, waits for, or blocks events. At runtime, all b-threads are synchronized, and an event is selected only if some b-thread requests it and none blocks it. The LLM-generated code below uses BPjs, a JavaScript library for BP~\cite{BarSinai2018BPjs}. In it, requirements 3 and 4 become one parameterized b-thread per tap, and requirements 5 and 6 are added as new b-threads. As opposed to \autoref{tab:req-matrix}, the changes are purely additive: no existing b-thread is edited. No pouring order is imposed (L1), and the outage rule lives in one place, regardless of how many devices it affects (L2). The conflict that the LLM resolved silently, between requirements 4, 5, and 6 in a kitchen during an outage, appears here as a state in which no pour can proceed, which BPjs's model checker can detect and report.

\smallskip
\noindent\begin{minipage}[t]{0.49\linewidth}
\begin{lstlisting}[style=BPjs,language=BPjs,basicstyle=\scriptsize\ttfamily,numbers=none,frame=none,aboveskip=0pt,belowskip=0pt]
// Requirements 1 to 4
function pourThrice(temp, room) {
  bthread(temp + room, function () {
    while (true) {
      sync({ waitFor: Event('Press', room) });
      for (let i = 0; i < 3; i++)
        sync({ request: Event(temp, room) });
    }
  });
}
['Kitchen', 'Bathroom'].forEach(r => {
  pourThrice('Hot', r);
  pourThrice('Cold', r);
});
\end{lstlisting}
\end{minipage}\hfill
\begin{minipage}[t]{0.49\linewidth}
\begin{lstlisting}[style=BPjs,language=BPjs,basicstyle=\scriptsize\ttfamily,numbers=none,frame=none,aboveskip=0pt,belowskip=0pt]
// Requirement 5
const pours = [Event('Hot', 'Kitchen'),
               Event('Cold', 'Kitchen')];
bthread('Alternate', function () {
  let last = null;
  while (true)
    last = sync({ waitFor: pours, block: last });
});
// Requirement 6
const hot = EventSet('Hot', e => e.name == 'Hot');
bthread('NoHotWhenOff', function () {
  while (true) {
    sync({ waitFor: Event('PowerOff') });
    sync({ waitFor: Event('PowerOn'),
           block: hot });
  }
});
\end{lstlisting}
\end{minipage}
\end{cacmsidebar}

\clearpage
\bibliographystyle{ACM-Reference-Format}
\bibliography{library-achiya,citations}

\end{document}